\documentclass[twocolumn,pre,superscriptaddress,10pt,aps,floatfix]{revtex4-2}

\usepackage[nice]{nicefrac}
\usepackage{graphicx,color}
\usepackage{amsmath,amssymb,bm,bbm}
\usepackage{amsmath}
\usepackage{braket}
\usepackage{bbold}
\usepackage{float}
\usepackage{placeins}
\usepackage{soul}
\usepackage{enumitem}
\usepackage{mathtools}
\usepackage{todonotes}
\usepackage{subdepth}
\usepackage[T1]{fontenc}

\usepackage{comment}

\usepackage[plainpages=false,pdfpagelabels,colorlinks=true,linkcolor=red,urlcolor=blue,citecolor=blue,pdftitle={},pdfauthor={},pdfdisplaydoctitle=true,pdfduplex=DuplexFlipLongEdge]{hyperref}

\definecolor{darkred}{rgb}{0.90,0.2,0.2}
\definecolor{darkgreen}{rgb}{0,0.60,.2}
\definecolor{darkblue}{rgb}{0.1,0.3,1}
\definecolor{grey}{cmyk}{0,0,0,0.25}
\definecolor{orange}{cmyk}{0,0.6,0.8,0}

\begin{document}

\title{Ergodicity-breaking crossover in two dimensions driven by Rydberg blockade}

\author{Kohei Ohgane}
\affiliation{Department of Theoretical Physics, J. Stefan Institute, SI-1000 Ljubljana, Slovenia}
\author{Patrycja  \L yd\.{z}ba}
\affiliation{Institute of Theoretical Physics, Wroclaw University of Science and Technology, 50-370 Wroc{\l}aw, Poland}
\author{Lev Vidmar}
\affiliation{Department of Theoretical Physics, J. Stefan Institute, SI-1000 Ljubljana, Slovenia}
\affiliation{Department of Physics, Faculty of Mathematics and Physics, University of Ljubljana, SI-1000 Ljubljana, Slovenia\looseness=-1}

\begin{abstract}
Stability of ergodicity-breaking regimes in two dimensions represents an exciting, yet relatively unexplored open question. This is in part due to the inefficiency of exact numerical methods when applied to two-dimensional crystalline lattices, which precludes obtaining useful information about the finite-size scaling properties. Here, we argue that a two-dimensional quantum gas of atoms quenched to random positions, subjected to Rydberg blockade and described by an XXZ Heisenberg Hamiltonian with power-law interactions, may overcome these methodological limitations. Studying the eigenstate properties such as purity, entanglement and participation entropies, we pinpoint the ergodicity-breaking crossover in finite systems. We identify a slow but robust drift with system size towards fully ergodic regime. Nevertheless, for experimentally available system sizes and moderate disorder strengths, both ergodic and nonergodic regimes can be detected. 
\end{abstract}
\maketitle

\section{Introduction}

\begin{figure*}[!t]
\includegraphics[width=\textwidth]{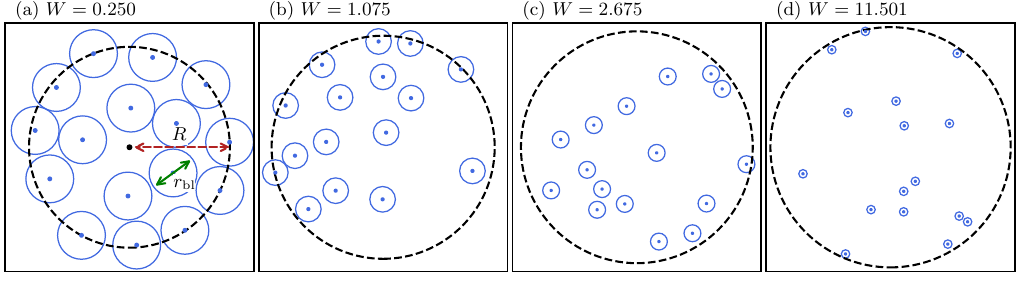}
\vspace{-0.2cm}
\caption{Exemplary configurations of $N=16$ spins for disorder strengths (a)~$W=0.25$, (b)~$W=1.075$, (c)~$W=2.675$ and (d)~$W=11.501$. The dashed black circle marks the disc of radius $R$, while the solid blue circles mark the blocked areas of diameter $r_\text{bl}$. 
The disorder is defined as $W \propto R^2/(N r_{\rm bl}^2)$, i.e., it is proportional to the ratio of the total area with the blocked area, see Eq.~\eqref{eq_W} for details.
In the thermodynamic limit $N\rightarrow\infty$, the configuration of spins in (a) becomes the close-packing configuration. 
}
\label{fig:blockade}
\end{figure*}

The breakdown of ergodicity induced by disorder in many-body quantum systems, known as many-body localization, has been extensively studied over the past two decades~\cite{alet_2018, abanin_2019, suntajs_20, sierant_2025}. 
Several characteristic features of the ergodicity-breaking regime have been established, including Poisson level statistics~\cite{oganesyan_huse_07}, area-law entanglement entropy~\cite{bauer_13, PhysRevLett.111.127201}, and the multifractality of many-body eigenstates in the computational basis~\cite{mace_19}. 
Despite that, the mechanisms responsible for the breakdown of ergodicity and the stability of the ergodicity-breaking regime in the thermodynamic limit, remain open questions.

Recently proposed avalanche mechanism provides a microscopic scenario for the destabilization of the ergodicity-breaking regime, in which a rare thermal inclusion progressively thermalizes surrounding localized degrees of freedom~\cite{deroeck_huveneers_17, deroeck_imbrie_17, luitz_huveneers_17, thiery_huveneers_18, goihl_eisert_19, gopalakrishnan_huse_19, potirniche_banerjee_19, crowley_chandran_20, suntajs_22, sels_22, morningstar_colmenarez_22, crowley_chandran_22b, szoldra_24}.  Crucially, this mechanism suggests a fundamental distinction between spatial dimensions: the ergodicity-breaking regime may persist in one dimension but not in two or higher dimensions in the thermodynamic limit~\cite{deroeck_huveneers_17, deroeck_imbrie_17}.

Meanwhile, in one dimension, numerical studies have revealed a systematic finite-size drift of the crossover point, the disorder strength separating ergodic and ergodicity-breaking behaviors for finite systems~\cite{suntajs_20, suntajs_bonca_20b, sels_polkovnikov_20, leblond_sels_21, krajewski_vidmar_22}. This observation raised the possibility that the ergodicity-breaking regime is a finite-size phenomenon, even in one dimension~\cite{sierant_2025}. 
Furthermore, rare resonances have been proposed as another mechanism for destabilizing the ergodicity-breaking regime~\cite{morningstar_colmenarez_22, ha_morningstar_23, biroli_hartmann_24, vanoni_long_26}. Remarkably, Ref.~\cite{crowley_chandran_22} argued that, incorporating rare resonances, the finite-size drift of the crossover point can occur in systems even if the ergodicity-breaking regime persists in the thermodynamic limit. Therefore, the stability of the ergodicity-breaking regime in the thermodynamic limit remains under debate.

In two dimensions, the stability of the ergodicity-breaking regime is much less explored than in one dimension, although signatures of ergodicity breakdown have been reported~\cite{choi_16, yan_17, wiater_18, urbanek_18, wahl_19, Kshetrimayum_goihl_20, sajna_20, chertov_21, decker_22, dziarmaga_22, kaczmarek_23, yao_xiang_23, li_24, li_25,  humpert_kennes_25, iwanek_25, hur_25, tian-ming_25, lunkin_ticea_26}. 
This stems from two technical bottlenecks. 
First, the crystalline lattice geometry in two dimensions restricts the system sizes accessible to exact diagonalization (ED), making systematic finite-size scaling more challenging than in one dimension. Indeed, Ref.~\cite{wiater_18} investigated various two-dimensional lattice geometries using ED, but did not systematically examine the finite-size scaling of the crossover point. 
The second bottleneck is associated with time evolution, widely employed in both numerics~\cite{yan_17, urbanek_18, Kshetrimayum_goihl_20, sajna_20,  dziarmaga_22, kaczmarek_23, humpert_kennes_25, iwanek_25} and experiments~\cite{choi_16, Signoles2021,  Franz2024, Franz2022, yao_xiang_23, hur_25, tian-ming_25, lunkin_ticea_26}. Recent experiments have reported a systematic finite-size drift of the critical disorder strength over the experimentally accessible timescale~\cite{hur_25, tian-ming_25}. 
However, the reliability of the crossover points extracted from time evolution remains a concern.
Near the ergodicity-breaking regime, relaxation times may grow exponentially with disorder~\cite{schiulaz_torres-herrera_19, sierant_delande_20, suntajs_20}, potentially exceeding the typical observation timescales. Thus, it is challenging to distinguish extremely slow thermalization from a genuine absence of thermalization.
For these reasons, the available evidence remains insufficient to assess the stability of the ergodicity-breaking regime in the thermodynamic limit.

Motivated by these bottlenecks, we draw inspiration from experiments that have observed slow relaxation and signatures of nonthermal behavior in thousands of Rydberg atoms~\cite{Signoles2021, Franz2024, Franz2022}. 
Rydberg atoms are subject to the Rydberg blockade, which imposes a minimum separation between them, and distribute at random positions, unlike in conventional setups based on optical lattices. Their spatial randomness gives rise to random van der Waals interactions, which can lead to ergodicity breakdown even in the absence of random potentials.
We emphasize that this feature is advantageous for numerical simulations because the system sizes accessible to ED are not restricted by the crystalline lattice geometry.

In this study, we address the fundamental question of whether the ergodicity-breaking regime can persist in the thermodynamic limit in two dimensions. To this end, we investigate a two-dimensional anisotropic Heisenberg XXZ model with all-to-all, power-law decaying couplings, corresponding to van der Waals interactions. Following the one-dimensional study~\cite{braemer_22}, we define the disorder strength as the ratio of the total available area to the area excluded by the minimum interatomic distance, see Fig.~\ref{fig:blockade}. Using ED, we compute several indicators of ergodicity breakdown, including entanglement entropies for various bipartitions, purity, and participation entropy. We then identify the crossover point as the value of the disorder strength at which these indicators exhibit the most rapid change. This approach has been successfully applied to two models with a well-established ergodicity-breaking transition: the non-interacting three-dimensional Anderson model~\cite{suntajs_prosen_21}, and the interacting quantum sun model~\cite{suntajs_24}. We find that the crossover point systematically drifts towards stronger disorder with increasing numbers of Rydberg atoms, and we observe no indications of an ergodicity-breaking transition. Yet, the drift is slow and for experimentally accessible system sizes, both ergodic and ergodicity-breaking regimes can be observed at moderate disorder.

Furthermore, we find that our results are consistent with the pair localization picture proposed in Ref.~\cite{braemer_22}, where the eigenstates in small systems are approximately described as product states of singlet and triplet pairs in the strong disorder limit. 
The pair localization gives rise to a qualitatively different picture of integrals of motion from that in models with disordered potentials, where local integrals of motion are obtained by dressing local degrees of freedom through interactions~\cite{PhysRevLett.111.127201,PhysRevB.90.174202,PhysRevB.97.064204}. 
This suggests the possibility that the mechanism for ergodicity breakdown in model under consideration may differ from those in conventional disordered models.

The remainder of the paper is organized as follows. In Sec.~\ref{sec:II_Model}, we describe the details of the model, its numerical implementation, and its connection to the experimental setup. We present the numerical results and estimate the finite-size crossover points for the various entanglement entropies and the purity in Sec.~\ref{sec:III_Entanglement}, and for the participation entropy in Sec.~\ref{sec:IV_Participation_entropy}. 
In Sec.~\ref{sec_mscp}, we examine the pair localization picture through the entanglement entropy of the most strongly coupled pair. 
Based on the finite-size dependence of these estimated crossover points, summarized in Fig.~\ref{fig:peaks}, we then discuss the fate of the ergodicity-breaking regime in the thermodynamic limit.
We conclude in Sec.~\ref{sec:V_Conclusion}.

\section{Model}\label{sec:II_Model}

We consider a 2D Heisenberg XXZ model on a disc of radius $R$. Its Hamiltonian is given by
\begin{eqnarray}
    \hat{H} = \frac{1}{2}\sum_{\substack{i,j=1 \\(j\neq i)}}^{N}J_{ij} (\hat{S}^{x}_{i}\hat{S}^{x}_{j} + \hat{S}^{y}_{i}\hat{S}^{y}_{j} + \Delta \hat{S}^{z}_{i}\hat{S}^{z}_{j}),\label{eq:Hamiltonian}
\end{eqnarray}
where $\hat{S}_{i}^{\alpha}$ with $\alpha\in\{x,y,z\}$ is the spin-$1/2$ operator acting on the $i$th spin located at $\mathbf{r}_{i}=(x_i,y_i)$ with $|\mathbf{r}_{i}|\le R$, while $N$ is the number of spins. The coupling $J_{ij}=J/r_{ij}^{a}$ decays polynomially with distance $r_{ij}=|\mathbf{r}_{i}-\mathbf{r}_{j}|$, while the anisotropy parameter $\Delta$ is negative and fixed. 
We highlight that the Hamiltonian from Eq.~(\ref{eq:Hamiltonian}) conserves the total magnetization along the $z$-axis, ${S}^{z}_\text{tot}=\langle\sum_{i}\hat{S}^{z}_{i}\rangle$. Therefore, we perform all calculations in a single symmetry sector with the smallest positive ${S}^{z}_\text{tot}$, i.e., ${S}^{z}_\text{tot}=1$ ($1/2$) for even (odd) $N$. As a consequence, we have $N_\downarrow=(N-2{S}^{z}_\text{tot})/2$ down spins.

A similar Heisenberg XXZ model with power-law interactions has been analytically studied in the presence of disordered potentials, with spins randomly distributed in $d$-dimensional space with a fixed average density~\cite{yao_laumann_14, burin_15, gutman_protopopov_16, tikhonov_mirlin_18}. In this model, ergodicity breakdown is predicted to occur at sufficiently strong disorder in finite systems, while ergodicity is expected to be restored in sufficiently large system sizes at any finite disorder strength~\cite{tikhonov_mirlin_18}. We emphasize that ergodicity breakdown is driven by disordered potentials in these previous studies. 
In contrast, we focus on ergodicity breakdown induced by strong spatial fluctuations of spin positions. 
Furthermore, ergodicity breakdown driven by disorder in the couplings of the same Hamiltonian as in Eq.\eqref{eq:Hamiltonian} has been investigated~\cite{braemer_22, prodius_aramthottil_26}. However, both previous studies considered one-dimensional geometries, whereas we investigate the two-dimensional case.

The Hamiltonian from Eq.~(\ref{eq:Hamiltonian}) can be realized in the Rydberg atom quantum simulator~\cite{Morgado_2021, Saffman_2010, Signoles2021, Franz2022, Franz2024}. In the experimental setup, a gas of ${}^{87}\mathrm{Rb}$ atoms is loaded into a deep optical dipole trap~\cite{GRIMM200095} at a low temperature (tens of $\mu K$). We will denote the electronic state of the $i$th atom as $\ket{nl_o}_{i}$, where $n$, $l$ and $o$ are principal, orbital and total angular momentum quantum numbers, respectively. 
In the next step, atoms are excited from their ground state $\ket{5S_{1/2}}_{i}$ to the Rydberg state $\ket{\downarrow}_{i}=\ket{nS_{1/2}}_{i}$, serving as a spin-down state, with the same parity (the same $l=S$), by a two-photon laser excitation via the intermediate $\ket{5P_{3/2}}_i$ state. 
The state $\ket{\downarrow}_i$ is coherently coupled to the second Rydberg state $\ket{\uparrow}_i = \ket{(n+1)S_{1/2}}_{i}$, serving as a spin-up state, by a two-photon microwave transition via an off-resonant $\ket{nP_{3/2}}_{i}$ state.
These two Rydberg states represent the spin-down and spin-up states of an effective spin-$1/2$ system, respectively.

\begin{figure*}[!t]
\includegraphics[width=\textwidth]{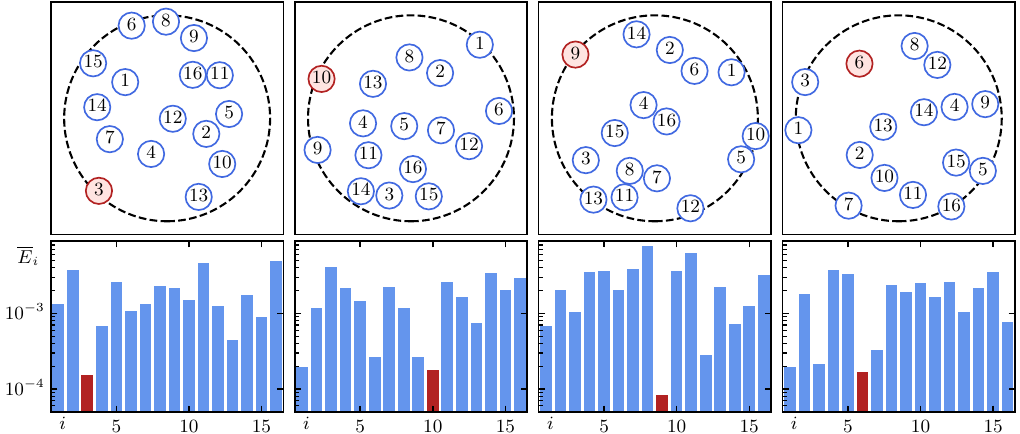}
\vspace{-0.2cm}
\caption{
The top row shows exemplary configurations of spins, while the bottom row shows the corresponding plots of the mean value $\overline{E}_{i}$, see Eq.~\eqref{def_barEi}, versus the spin index $i$. 
In the top row, the black dashed circle and the blue circles represent the disc and the blockade areas, respectively, as in Fig.~\ref{fig:blockade}. The numbers inside these circles represent the spin indices. The most weakly coupled spin corresponding to the smallest $\overline{E}_{i}$ is marked in red. We consider $N=16$ spins and disorder strength $W=0.869$.
}
\label{fig:def_weak_coupling}
\end{figure*}

Dipole-dipole interactions between Rydberg states of different atoms are generally dominant due to their large dipole moments. However, because the ground state $\ket{5S_{1/2}}_{i}$ and Rydberg states $\ket{\uparrow}_{i}$ and $\ket{\downarrow}_{i}$ have the same parity, the first-order dipole-dipole interaction vanishes for all pair states. As a result, van der Waals interactions, which emerge in the second-order perturbation theory~\cite{Morgado_2021, Signoles2021}, become relevant. We note that, since the dipole moment of the ground state is much smaller than that of Rydberg states, the van der Waals interactions involving the ground state are negligible.

The van der Waals interactions shift the energy of the state $\ket{\downarrow}_{i}\otimes\ket{\downarrow}_{j}$ for nearby atoms, so that it becomes off-resonant with the laser. Consequently, the simultaneous excitation of two atoms within the blockade radius $r_{\mathrm{bl}}$, typically a few $\mu\mathrm{m}$, is strongly suppressed. This phenomenon is known as the Rydberg blockade~\cite{Reetz_Lamour_2008,Urban_2009,Ma_2019}. 
It sets a minimum distance between the randomly positioned Rydberg atoms during the preparation protocol. Initially, the atoms are densely distributed within the optical dipole trap. Upon two-photon laser excitation, the Rydberg blockade suppresses the simultaneous excitation of nearby atoms, resulting in a random spatial distribution of Rydberg atoms with a minimum separation set by the blockade radius $r_{\mathrm{bl}}$, as sketched in Fig.~\ref{fig:blockade}.
Moreover, the sparsity of the Rydberg atom distribution is controlled by tuning the durations of the excitation pulse~\cite{Signoles2021, Franz2022} and the time-of-flight expansion~\cite{Franz2022}. The former controls the fraction of atoms excited to the Rydberg state~\cite{ferreira_cao_20, Franz2022}, while the latter controls the volume occupied by the ground state atoms through free expansion after the optical dipole trap is turned off~\cite{Franz2022}. Together, these procedures enable the preparation of a sparse distribution while keeping a large number of Rydberg atoms. 
We note that the Rydberg atoms can be regarded as fixed in position during the simulation:
at temperatures of tens of $\mu\mathrm{K}$, the atoms move less than about 1 $\mu\mathrm{m}$ within 10 $\mu\mathrm{s}$, which is small compared to the typical distance between Rydberg atoms. The lifetimes of both Rydberg states ($\approx 50 \mu\mathrm{s}$ at room temperature) are comparable to or longer than the duration of the simulations (up to tens of $\mu\mathrm{s}$).

As already explained, for Rydberg atoms separated by more than $r_{\mathrm{bl}}$, the van der Waals interactions govern the spin dynamics. These interactions give rise to both Ising and spin-exchange terms, enabling the realization of the Hamiltonian in Eq.~\eqref{eq:Hamiltonian} with $a=6$~\cite{Signoles2021}. In this study, we fix the anisotropy to $\Delta=-0.73$, which corresponds to the pair of states $48S_{1/2}$ and $49S_{1/2}$~\cite{Signoles2021}.
We also note that our system is two-dimensional, while the realization in experiments, such as the one in Refs.~\cite{Signoles2021, Franz2024, Franz2022}, is three-dimensional.

In the present model, the random positions of spins respecting the Rydberg blockade, $r_{ij} \geq r_\text{bl}$, constitute the source of disorder. Therefore, its strength is related to the ratio of the total area, $V=\pi R^2$, to the blocked area, $V_\text{bl}=N\pi (r_\text{bl}/2)^2$, and can be defined as
\begin{equation}
\label{eq_W}
    W = \eta R^{2}/(Nr_{\mathrm{bl}}^{2}).
\end{equation}
The parameter $\eta=\pi/\sqrt{12}$ is known as the 2D close-packing ratio and is equal to the maximal density $\rho=V_\text{bl}/V$ in the thermodynamic limit~\cite{fejes_42}. Consequently, the positions of spins approach the close-packing configuration (with the angular orientation being the only degree of freedom) for $W\rightarrow 1/4$, while they become uniformly distributed for $W\rightarrow \infty$. We emphasize that the thermodynamic limit can be defined in two consistent ways. As the number of spins $N$ increases, one can either simultaneously increase the disc radius $R$ or decrease the Rydberg blockade $r_\text{bl}$, ensuring that the density $\rho$ is kept constant. In this manuscript, we adopt the first approach. We emphasize that the definition of a disorder strength from Eq.~\eqref{eq_W} has been introduced in Ref.~\cite{braemer_22}. We also consider a slightly different definition of the disorder strength in Appendix~\ref{sec:app_def_W}.

In Fig.~\ref{fig:blockade}, we show exemplary configurations of spins for $N=16$ and different $W$. Note that generating a random configuration of spins amounts to randomly placing $N$ rigid circles with radius $r_{\mathrm{bl}}/2$ on a disc with radius $R$. We accomplish this in two steps. First, we prepare an initial configuration with rigid circles placed on a hexagonal lattice. Next, we perform $500$ iterations, in which we displace positions of all spins by random distances in random directions. In each iteration, we respect the restrictions $|\mathbf{r}_{i}|\le R$ and $r_{ij} \geq r_\text{bl}$. Further details can be found in Appendix~\ref{sec:app_configurations}.

\section{Entanglement entropy measures} \label{sec:III_Entanglement}

One of the most standard measures of non-local quantum correlations is the bipartite von Neumann entanglement entropy~\cite{bennett_bernstein_96, eisert_10}. It can be calculated for a system in the energy eigenstate $\ket{\alpha}$ described by the density matrix $\rho=\ket{\alpha}\bra{\alpha}$ after its bipartition into a connected subsystem A with $N_\text{A}$ spins and environment B with $N-N_\text{A}$ spins. For a reduced density matrix $\rho_A=\text{Tr}_\text{B}\left[\rho\right]$, which is obtained after tracing out all of the degrees of freedom of the environment B, the von Neumann entanglement entropy is given by
\begin{equation}
\label{eq_e_mwcs}
    S = -\text{Tr}\left[\rho_\text{A}\ln\rho_\text{A}\right].
\end{equation}
In this study, we calculate $\overline{S}=\langle\langle S\rangle_\alpha\rangle_{n_s}$ with $\langle...\rangle_\alpha$ and $\langle...\rangle_{n_s}$ standing for the averaging over energy eigenstates and Hamiltonian realizations, respectively. Moreover, we consider the subsystem A as the most weakly coupled spin in Sec.~\ref{sec_mwcs}, the most strongly coupled pair of spins in Sec.~\ref{sec_mscp}, and half of spins in Sec.~\ref{sec_half}.

\subsection{Most weakly coupled spin} \label{sec_mwcs}

We first consider the entanglement entropy of the most weakly coupled spin, $\overline{S}_\text{spin}$. This choice is inspired by recent studies of the ergodicity-breaking transition in the quantum sun model, which showed that properties of a single spin, weakly coupled to the rest of the system, is a sensitive probe of the ergodicity breakdown~\cite{suntajs_24, kliczkowski_24, Swietek_2025, swietek_hopjan_25}.

In order to determine $\overline{S}_\text{spin}$, we rewrite the Hamiltonian from Eq.~(\ref{eq:Hamiltonian}) as
\begin{equation}
    \hat{H}=\sum_{i=1}^{N}\hat{\mathcal{H}}_{i},
\end{equation}
where the operator $\hat{\mathcal{H}}_{i}$ denotes the coupling of $i$th spin to all other spins,
\begin{eqnarray}
\hat{\mathcal{H}}_{i} = \sum_{\substack{j=1 \\(j\neq i)}}^{N}\frac{J_{ij}}{2}(\hat{S}_{i}^{x}\hat{S}_{j}^{x} + \hat{S}_{i}^{y}\hat{S}_{j}^{y} + \Delta\hat{S}_{i}^{z}\hat{S}_{j}^{z}).
\end{eqnarray}
We then quantify the coupling strength of the $i$th spin to the rest of the system by the following mean value:
\begin{equation} \label{def_barEi}
    \overline{E}_{i} = \frac{1}{\mathcal{D}}|\mathrm{Tr}[\hat{\mathcal{H}}_{i}]|,
\end{equation}
where the trace is performed within the symmetry sector with the smallest positive $S^z_\text{tot}$ having the dimension $\mathcal{D}$. In the top and bottom rows of Fig.~\ref{fig:def_weak_coupling}, we plot the exemplary configurations of spins together with the corresponding mean values $\overline{E}_{i}$, respectively. We fix the number of spins to $N=16$ and the disorder strength to $W=0.869$. Results show that the spin with the lowest $\overline{E}_{i}$, which is marked in red, is indeed the most separated from the cloud and, so, it can be considered as the most weakly coupled spin.

Consequently, $\overline{S}_\text{spin}$ can be calculated as the entanglement entropy from Eq.~(\ref{eq_e_mwcs}) for the subsystem A corresponding to the most weakly coupled spin, which state is described by the reduced density matrix $\rho_\text{spin}$. Its maximal value is given by the logarithm of the number of degrees of freedom of A, $\text{Max}\{\overline{S}_\text{spin}\}=\ln 2$, and it is attained for a maximally mixed state. Simultaneously, it vanishes for a pure state. 

\begin{figure}[!t]
\includegraphics[width=1.0\columnwidth]{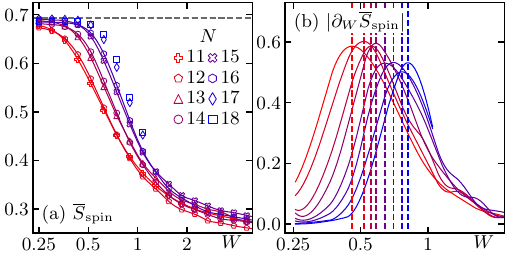}
\vspace{-0.2cm}
\caption{(a) Entanglement entropy $\overline{S}_\text{spin}$ of the most weakly coupled spin and (b) its derivative $|\partial_W \overline{S}_\text{spin}|$ versus $W$. All results were averaged over $400$ ($231$ for $N=11$) energy eigenstates and $10^{3}-3\times10^{4}$ Hamiltonian realizations. The horizontal line in (a) indicates the theoretical upper bound ${\rm Max}\{\bar{S}_{\mathrm{spin}}\} = \ln 2$, attained when the most weakly coupled spin is maximally entangled.  
Maxima of $|\partial_W \overline{S}_\text{spin}|$ emerge at $W_{\rm spin}^*$ and are marked with dashed vertical lines in (b).
The scaling of $W_{\rm spin}^*$ with $N$ is shown in Fig.~\ref{fig:peaks}.
}
\label{fig:Sent_weakest}
\end{figure}

In Fig.~\ref{fig:Sent_weakest}(a), we present $\overline{S}_\text{spin}$ as a function of $W$ for $N\le 18$. It is apparent that $\overline{S}_\text{spin}$ develops a plateau with a maximal value $\overline{S}_\text{spin}=\ln2\approx 0.69$ at small disorders $W\lesssim 0.5$, and the width of the plateau increases with the number of spins $N$. We identify this regime as ergodic.
Moreover, $\overline{S}_\text{spin}$ decreases below $\overline{S}_\text{spin}\approx0.3$ for larger disorders $W\gtrsim 2.0$. We identify this regime as ergodicity-breaking. 

Finally, we relate the crossover disorder strength, $W^*_\text{spin}$, to the point of the fastest decrease of $\overline{S}_\text{spin}$~\cite{suntajs_24}. This point corresponds to the maximum of the derivative $|\partial_W \overline{S}_\text{spin}|$, with $\partial_W \equiv \partial/ \partial W$, and can be computed numerically by first interpolating the data using interp1d from scipy.interpolate, and then differentiating the resulting function using the derivative from scipy.misc. In Fig.~\ref{fig:Sent_weakest}(b), we depict $|\partial_W \overline{S}_\text{spin}|$ as a function of $W$ for $N\le 18$. In agreement with previous observations, $|\partial_W \overline{S}_\text{spin}|$ exhibits a single peak around $W\approx 0.5$, which is marked by a dashed vertical line, which drifts towards larger disorder strengths $W$ with increasing number of spins $N$. We also plot the inverse of this maximum, $1/W^*_\text{spin}$, versus the inverse of system size, $1/L$, in Fig.~\ref{fig:peaks} (blue triangles). The relation appears to be reasonably well described by a linear function for the considered $N\le 18$.

Although the von Neumann entanglement entropy of the most weakly coupled spin, $\overline{S}_\text{spin}$, captures the ergodicity-breaking crossover in the present system, it is desirable to also study other measures of non-local quantum correlations that can be experimentally measured~\cite{Brydges_2019,Bluvstein_2022}, such as purity or second-order Rényi entropy. For this reason, we complement the study with the calculation of the purity,
\begin{eqnarray}
    \gamma = \mathrm{Tr}[\hat{\rho}_{\mathrm{spin}}^{2}]\,,
\end{eqnarray}
which we then average over energy eigenstates and Hamiltonian realizations to obtain $\overline{\gamma}=\langle\langle \gamma\rangle_\alpha\rangle_{n_s}$. We highlight that its minimal value is given by the inverse of the number of degrees of freedom of A, $\text{Min}\{\overline{\gamma}\}=1/2$, and it is attained for a random state, for which the subsystem is maximally mixed. Simultaneously, its maximal value approaches one in the opposite limit when the subsystem is close to a pure state.

\begin{figure}[!t]
\includegraphics[width=1.0\columnwidth]{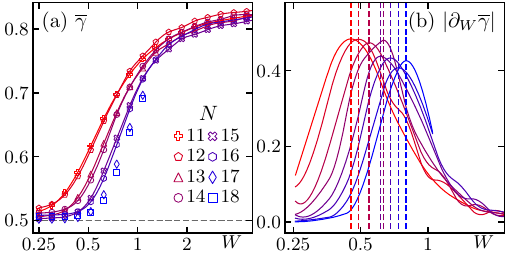}
\vspace{-0.2cm}
\caption{(a) Purity $\overline{\gamma}$ of the most weakly coupled spin and (b) its derivative $|\partial_W \overline{\gamma}|$ versus $W$. All results were averaged over $400$ ($231$ for $N=11$) energy eigenstates and $10^{3}-3\times10^{4}$ Hamiltonian realizations. The horizontal line in (a) indicates the theoretical lower bound ${\rm Min}\{\bar{\gamma}\}=0.5$, attained when $\hat{\rho}_{\mathrm{spin}}$ is maximally mixed. 
Maxima of $|\partial_W \overline{\gamma}|$ emerge at $W_{\rm purity}^*$ and are marked with dashed vertical lines in (b).
The scaling of $W_{\rm purity}^*$ with $N$ is shown in Fig.~\ref{fig:peaks}.
}
\label{fig:purity}
\end{figure}

We show $\overline{\gamma}$ as a function of $W$ for $N\le 18$ in Fig.~\ref{fig:purity}(a), and observe a qualitatively similar behavior as in Fig.~\ref{fig:Sent_weakest}(a). Specifically, the purity $\overline{\gamma}$ of a subsystem agrees with that of a maximally mixed state, $\overline{\gamma}=0.5$, in the small disorder regime $W\lesssim 0.5$, while it approaches that of a pure state, $\overline{\gamma}\gtrsim 0.8$, in the large disorder regime $W\gtrsim 2.0$. Moreover, the system seems to drift towards a broader ergodic regime with increasing the number of spins. This observation is further confirmed in Fig.~\ref{fig:purity}(b), which depicts the derivatives $|\partial_W \overline{\gamma}|$ as functions of $W$ for $N\le 18$. The maxima of $|\partial_W \overline{\gamma}|$ determine the crossover disorders $W^*_\text{purity}$ and are marked by dashed vertical lines. They are close to the maxima of $|\partial_W \overline{S}_\text{spin}|$ denoted by $W_{\rm spin}^*$, compare also the blue triangles and brown stars in Fig.~\ref{fig:peaks}.

\subsection{Most strongly coupled pair of spins} \label{sec_mscp}

In the XXZ Heisenberg model with power-law interactions considered here, disorder arises from the quenched positions of spins, rather than from a random~\cite{basko_06, znidaric_08} or quasiperiodic~\cite{iyer_13,schreiber_15} potential as in paradigmatic systems studied in the context of many-body localization. Consequently, a possible mechanism of localization may be different, and we briefly describe it below. More details can be found in Ref.~\cite{braemer_22, armathottil_sierant_24, prodius_aramthottil_26}.

In the limit of large disorder, the system can be divided into $N/2$ pairs of spins with indices $\{(i,i')\}$. The couplings between spins within the same pair are stronger than those between spins in different pairs, i.e., $J^{i i'}\gg J^{i j\neq i'}$. Therefore, by applying the iterative procedure of decoupling the strongest-coupled spin pairs~\cite{braemer_22}, the Hamiltonian in Eq.~(\ref{eq:Hamiltonian}) can be approximated by the effective one: 
\begin{equation} \label{eq_approx}
    \hat{H}_\text{pair} = \sum_{\{(i,i')\}}J_{ii'} \hat{\mathcal{H}}_{ii'}+\sum_{\substack{\{(i,i')\},\{(j,j')\} \\ (i,i')\neq (j,j') } } \tilde{J}_{ii'}^{jj'}\hat{T}_{ii'}\hat{T}_{jj'},
\end{equation}
where $\hat{\mathcal{H}}_{ii'}=\hat{S}^{x}_{i}\hat{S}^{x}_{i'} + \hat{S}^{y}_{i}\hat{S}^{y}_{i'} + \Delta \hat{S}^{z}_{i}\hat{S}^{z}_{i'}$ has two-body eigenstates $\ket{k}=\ket{\downarrow\downarrow},\ket{\uparrow\uparrow},1/\sqrt{2} (\ket{\uparrow\downarrow}\pm\ket{\downarrow\uparrow})$, with the corresponding two-body eigenvalues $\varepsilon_k=\Delta,\Delta,\pm\Delta-2$. The second term in $\hat{H}_\text{pair}$ describes the Ising-like interactions between pairs with $\tilde{J}_{ii'}^{jj'} = \Delta(J_{ii'}+J_{ij'}+J_{ji'}+J_{jj'})$ and $2\hat{T}_{ii'} = \ket{\uparrow\uparrow}\bra{\uparrow\uparrow}_{ii'}\otimes\mathbbm{1}-\ket{\downarrow\downarrow}\bra{\downarrow\downarrow}_{ii'} \otimes\mathbbm{1}$, where $\ket{...}\bra{...}_{ii'}$ is a projection operator acting on a pair of spins, while $\mathbbm{1}$ is an identity operator acting on remaining spins. Since $\hat{H}_\text{pair}$ is diagonal in the many-body basis generated from tensor products of $\ket{k}$, it commutes with two-body operators $P^k_{ii'}=\ket{k}\bra{k}_{ii'}\otimes\mathbbm{1}$. Consequently, $P^k_{ii'}$ may act as emergent local integrals of motion (LIOMs) at large disorders, and are analogous to l-bits commonly discussed in standard studies of many-body localization~\cite{PhysRevLett.111.127201, PhysRevB.90.174202, PhysRevB.97.064204}.

\begin{figure}[!t]
\includegraphics[width=1.0\columnwidth]{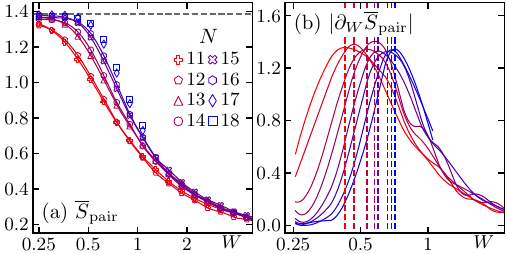}
\vspace{-0.2cm}
\caption{(a) Entanglement entropy $\overline{S}_\text{pair}$ of the most strongly coupled pair and (b) its derivative $|\partial_W \overline{S}_\text{pair}|$ versus $W$. All results were averaged over $400$ ($231$ for $N=11$) energy eigenstates and $10^{3}-3\times10^{4}$ Hamiltonian realizations. The horizontal line in (a) represents the theoretical upper bound ${\rm Max}\{\bar{S}_{\mathrm{pair}}\} = \ln 4$, attained when the most strongly coupled pair is maximally entangled with the rest of the system.
Maxima of $|\partial_W \overline{S}_\text{pair}|$ emerge at $W_{\rm pair}^*$ and are marked with dashed vertical lines in (b).
The scaling of $W_{\rm pair}^*$ with $N$ is shown in Fig.~\ref{fig:peaks}.
}
\label{fig:Sent_strongest}
\end{figure}

If the described mechanism of localization is relevant, then the most strongly coupled pair of spins should be the first to decorrelate from the cloud as the system approaches the ergodicity-breaking crossover. 
In context of entanglement entropies, this should imply $W_{\rm pair}^* < W_{\rm spin}^*$, where $W_{\rm pair}^*$ is the crossover value of the entanglement entropy $\overline{S}_{\mathrm{pair}}$ from Eq.~(\ref{eq_e_mwcs}), with the subsystem A corresponding to two spins with the smallest distance between them. 
Their state is described by the reduced density matrix $\rho_\text{pair}$, for which $\text{Max}\{{\overline{S}_{\mathrm{pair}}}\}=\ln 4$. The results of numerical calculations are presented in Fig.~\ref{fig:Sent_strongest}.

As expected, $\overline{S}_{\mathrm{pair}}$ captures the ergodicity-breaking crossover, since it develops a plateau with a maximal value $\overline{S}_{\mathrm{pair}}=\ln 4 \approx 1.39$ at small disorders $W\lesssim 0.5$ and is highly suppressed at large disorders $W\gtrsim 2.0$. 

There are two features of $\overline{S}_{\mathrm{pair}}$ that support the pair formation picture. The first feature is that on the ergodicity-breaking side, the entanglement entropy of the most strongly coupled pair of spins, see Fig.~\ref{fig:Sent_strongest}(a), is closer to zero than that of the most weakly coupled single spin, see Fig.~\ref{fig:Sent_weakest}(a). 
For example, at $W=3$ in Figs.~\ref{fig:Sent_weakest}(a) and~\ref{fig:Sent_strongest}(a), we get $\overline{S}_{\rm spin} \approx 0.3$ and $\overline{S}_{\rm pair}\approx0.2$, respectively.
Hence, $\rho_\text{pair}$ is better approximated by the density matrix of a pure state than $\rho_\text{spin}$. 

The second feature is that the crossover disorder strengths $W^*_\text{pair}$, established from the peaks of $|\partial_W \overline{S}_\text{pair}|$ shown in Fig.~\ref{fig:Sent_strongest}(b), are consistently smaller than $W^*_\text{spin}$, which is established from the peaks of $|\partial_W \overline{S}_\text{spin}|$ shown in Fig.~\ref{fig:Sent_weakest}(b). 
This difference can be observed in Fig.~\ref{fig:peaks}, where orange squares and blue triangles slightly deviate. 
However, the magnitude of the difference is quite small, of the order of $0.1$, and hence the results presented here provide only an evidence for the pair-localization scenario rather than a proof.

\subsection{Half of spins} \label{sec_half}

We complement the study with the most common bipartition, in which the subsystem A, while being connected, comprises a finite fraction of all spins, $f=N_\text{A}/N$. We focus on $N_\text{A}=\left[N/2\right]$, where $\left[...\right]$ denotes the integer part, so that $f=0.5$ and $f\rightarrow 0.5$ for even and odd numbers of spins, respectively. We refer to the corresponding entanglement entropy as $\overline{S}_\text{half}$. 

\begin{figure}[!t]
\includegraphics[width=1.0\columnwidth]{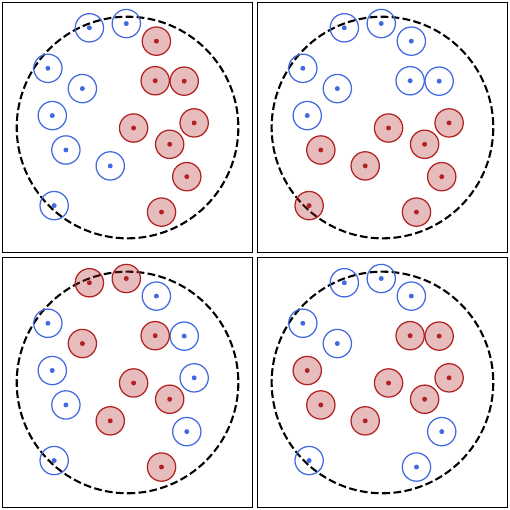}
\vspace{-0.2cm}
\caption{Exemplary bipartitions of a single configuration of $N=16$ spins and $W=0.869$. The black dashed circle and the solid circles represent the disc and the blockade areas, as in Fig.~\ref{fig:blockade}. The spins corresponding to the subsystem A and the environment B are marked by filled red and empty blue circles, respectively.}
\label{fig:Bipartition_2}
\end{figure}

We note that defining such a bipartition is not straightforward for a two-dimensional system that is not placed on a crystalline lattice. In this study, we adopted a protocol, in which we pick up $N_\text{A}$ spins based on their smallest distance from a fixed point on a disc, marked as $\mathbf{X}$. To obtain elongated clouds, the coordinate system is rotated around the origin by an angle $\theta$ with one axis stretched and the other one compressed with a scaling factor $\phi$. For each configuration of spins, we create an ensemble of $100$ bipartitions corresponding to different sets of parameters $\{\mathbf{X},\theta,\phi\}$. Exemplary bipartitions for the same configuration of spins with $N=16$ and $W=0.869$ are presented in Fig.~\ref{fig:Bipartition_2}. More details on the protocol can be found in Appendix~\ref{sec:app_bipartitions1}. We note that in Appendix~\ref{sec:app_bipartitions2}, we also considered a different method of performing bipartition. 
The resulting entanglement entropy $\overline{S}_\text{half}^{(2)}$ is consistent with the one presented in this section, compare Fig.~\ref{fig:Sbipart} in Appendix~\ref{sec:app_bipartitions2} with Fig.~\ref{fig:Sent_half} in the main text.

In the ergodic regime, the entanglement entropy averaged over energy eigenstates is proportional to the number of spins in the subsystem A, up to some sub-leading corrections~\cite{Vidmar_2017, PRXQuantum.3.030201}. Consequently, $\overline{S}_\text{half}/(N_\text{A}\ln 2)$ does not vanish with $N$. This behavior is known in the lattice systems as the volume law~\cite{PhysRevE.87.042135, Beugeling_2015, Vidmar_2017, PhysRevX.8.021026, PRXQuantum.3.030201}. Furthermore, in the thermodynamic limit, $\overline{S}_\text{half}$ approaches the entanglement entropy averaged over Haar-random pure states in the Hilbert space, which we denote as ${S}_\text{pure}$. This quantity, known as the Page result, was originally derived for an arbitrary number of down spins~\cite{PhysRevLett.71.1291} and has recently been generalized to a fixed number of down spins, i.e., to a fixed total magnetization sector~\cite{Vidmar_2017, PRXQuantum.3.030201}. 
In the many-body localized regime, it is expected that $\overline{S}_{\mathrm{half}}$ is proportional to the number of spins on the boundary of the subsystem A~\cite{bauer_13}. This leads to the vanishing of $\overline{S}_\text{half}/(N_\text{A}\ln 2)$ with $N$, the behavior known in lattice systems as the area law.

\begin{figure}[!t]
\includegraphics[width=1.0\columnwidth]{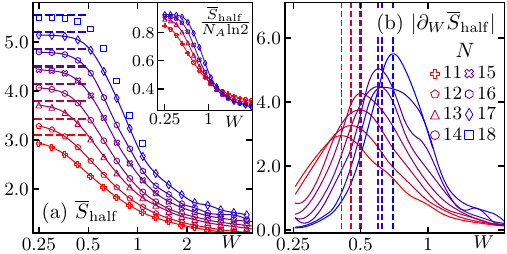}
\vspace{-0.2cm}
\caption{(a) Entanglement entropy $\overline{S}_\text{half}$ of half of spins and (b) its derivative $|\partial_W \overline{S}_\text{half}|$ versus $W$. All results were averaged over $400$ ($231$ for $N=11$) energy eigenstates and $10^{3}-5\times10^{3}$ Hamiltonian realizations. Each dashed horizontal line in (a) corresponds to the entanglement entropy averaged over Haar-random pure states in the Hilbert space with a fixed number of down spins, $S_\text{pure}$, which is defined in Eq.~(45) from Ref.~\cite{PRXQuantum.3.030201}. 
Specifically, $S_{\mathrm{pure}} \approx 3.11, 3.43, 3.80, 4.14, 4.50, 4.85, 5.19$ and $5.55$ for $L=11$--$18$, respectively.
The inset in (a) shows $\overline{S}_\text{half}/(N_{\rm A}\ln 2)$ for a single symmetry sector with $S^z_\text{tot}=1/2$. Maxima of $|\partial_W \overline{S}_\text{half}|$ emerge at $W_{\rm half}^*$ and are marked with dashed vertical lines in (b).
The scaling of $W_{\rm half}^*$ with $N$ is shown in Fig.~\ref{fig:peaks}.
}
\label{fig:Sent_half}
\end{figure}

We present $\overline{S}_{\mathrm{half}}$ as a function of $W$ for $N\le 18$ in Fig.~\ref{fig:Sent_half}(a). The results confirm that $\overline{S}_{\text{half}}$ has a plateau for low disorders $W\lesssim 0.5$ that is close to ${S}_\text{pure}$, see the dashed horizontal lines in Fig.~\ref{fig:Sent_half}(a). The width of the plateau increases, while the difference ${S}_\text{pure}-\overline{S}_{\text{half}}$ decreases as the number of spins increases. We relate the crossover disorder strength, $W_\text{half}^*$, to the maximum of the derivative, $|\partial_W \overline{S}_\text{half}|$, see Fig.~\ref{fig:Sent_half}(b). 

In the inset of Fig.~\ref{fig:Sent_half}(a), we show the entanglement entropy density, $\overline{S}_{\mathrm{half}}/(N_{\rm A} \ln 2)$, as a function of the disorder strength, $W$, for odd $N$. 
We observe that at $W>1$ and $N \leq 18$, which corresponds to $W>W_{\rm half}^*$ in Fig.~\ref{fig:Sent_half}(a), $\overline{S}_{\mathrm{half}}/(N_{\rm A} \ln 2)$ decreases with $N$, signaling the breakdown of volume-law entanglement.

\section{Participation entropy}\label{sec:IV_Participation_entropy}

The breakdown of ergodicity is also reflected in the structure of energy eigenstates, which can be investigated using quantities such as the inverse participation ratio and participation entropy. These have become some of the most common tools for detecting the transitions to ergodicity-breaking regimes in both non-interacting~\cite{thouless_74, kramer_93, evers_08, suntajs_prosen_21} and interacting~\cite{buccheri_11, deluca_13, detomasi_21, luitz_laflorencie_15, mace_19} systems.

In this manuscript, we focus on the participation entropy, defined as
\begin{eqnarray}
S_{\mathrm{P}} = -\mathrm{ln}\sum_{a }|\braket{a|\alpha}|^{4},
\end{eqnarray}
where $\braket{a|\alpha}$ are coefficients of the energy eigenstate, $|\alpha\rangle$, written in the basis of product states, $\ket{a}=\{\ket{\uparrow},\ket{\downarrow}\}^{\otimes N}$. It would be interesting to also consider an alternative basis constructed from tensor products of $|k\rangle$, see Sec.~\ref{sec_mscp}, at least for even $N$. We leave this for future work. 

\begin{figure}[!t]
\includegraphics[width=1.0\columnwidth]{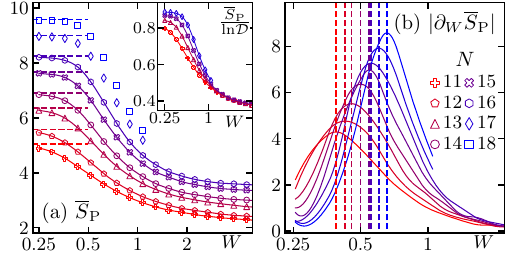}
\vspace{-0.2cm}
\caption{(a) Participation entropy $\overline{S}_\text{P}$ and (b) its derivative $|\partial_W \overline{S}_\text{P}|$ versus $W$. All results were averaged over $400$ ($231$ for $N=11$) energy eigenstates and $10^{3}-3\times10^{4}$ Hamiltonian realizations. Each dashed horizontal line in (a) corresponds to the RMT prediction, i.e., $\ln (\mathcal{D}/3)$. The inset in (a) shows $\overline{S}_\text{P}/(\ln\mathcal{D})$ for a single symmetry sector with $S^z_\text{tot}=1/2$. Maxima of $|\partial_W \overline{S}_\text{P}|$ emerge at $W_{\rm P}^*$ and are marked with dashed vertical lines in (b).
The scaling of $W_{\rm P}^*$ with $N$ is shown in Fig.~\ref{fig:peaks}.
}
\label{fig:Sp}
\end{figure}

The maximal value of $S_{\mathrm{P}}$ is attained for a fully delocalized state in the product state basis, for which $\braket{a|\alpha}=\mathcal{D}^{-1/2}$ and $S_{\mathrm{P}} = \ln\mathcal{D}$. We recall that $\mathcal{D}$ is the symmetry sector dimension. In the ergodic regime, the Hamiltonian matrix is expected to behave as a random matrix from the Gaussian Orthogonal Ensemble (GOE). Its eigenstates are delocalized in an arbitrary non-fine-tuned basis, but the average participation entropy acquires a slightly smaller than maximal value, i.e., $\overline{S}_{\mathrm{P}} = \mathrm{ln}(\mathcal{D}/3)$~\cite{ZELEVINSKY199685}. Simultaneously, for a localized state that is a linear combination of a finite number of product states, $S_{\mathrm{P}} = {const}$. Finally, in the intermediate case, the participation entropy can be expressed as $S_{\mathrm{P}} = d_f\ln\mathcal{D}+b_f$, where $d_f\in(0,1)$ represents the fractal dimension~\cite{mace_19} and $b_f$, if negative, may be related to the nonergodicity volume~\cite{Garc_a_Mata_2017}.

In Fig.~\ref{fig:Sp}(a), we show the average participation entropy $\overline{S}_{\mathrm{P}}$ as a function of $W$ for $N\le 18$. As expected, $\overline{S}_{\mathrm{P}}$ develops a plateau for $W\lesssim 0.5$ with a value matching the GOE prediction, see dashed horizontal lines in Fig.~\ref{fig:Sp}(a). Its width grows with the number of spins. Simultaneously, $\overline{S}_{\mathrm{P}}$ for $W\gtrsim 0.5$ is significantly smaller but still appears to increase with $N$, and thus with $\mathcal{D}$. This suggests that in the ergodicity-breaking regime, the energy eigenstates are fractal (or multifractal) rather than localized in the product state basis considered here. This observation is consistent with some of the previous studies of many-body localization~\cite{mace_19}. We associate the crossover disorder strength, $W_\text{P}^*$, with the maximum of the derivative, $|\partial_W \overline{S}_\text{P}|$, see Fig.~\ref{fig:Sp}(b). Its finite-size scaling closely resembles that observed in other measures of ergodicity, see Fig.~\ref{fig:peaks}. Finally, we plot the participation entropy density, $\overline{S}_{\mathrm{P}}/\ln\mathcal{D}$, only for odd $N$ in the inset of Fig.~\ref{fig:Sp}(a), which corresponds to the fractal dimension, $d_f$, in the thermodynamic limit. We note that $b_f$ potentially vanishes or changes sign for $W$ larger than $W_{\text{P}}^{*}$.

\section{Discussion and Conclusions} \label{sec:V_Conclusion}

Predicting stability of an ergodicity-breaking regime in an interacting system is a challenging question. 
While this problem has been widely studied in one dimension~\cite{sierant_2025}, we here addressed it in a two-dimensional space by studying a two-dimensional gas of Rydberg atoms quenched to random positions and subjected to Rydberg blockade. This system realizes the XXZ Heisenberg model with power-law interactions and is accessible in the state-of-the-art experiments~\cite{Morgado_2021, Saffman_2010, Signoles2021, Franz2022, Franz2024}.
In contrast to conventional studies of many-body localization, the disorder originates from random positions rather than a random potential. This may lead to an alternative description of ergodicity-breaking regime in finite systems, where, for example, pairs of strongly coupled atoms act as emergent local integrals of motion~\cite{braemer_22}.

\begin{figure}[!t]
\includegraphics[width=1.0\columnwidth]{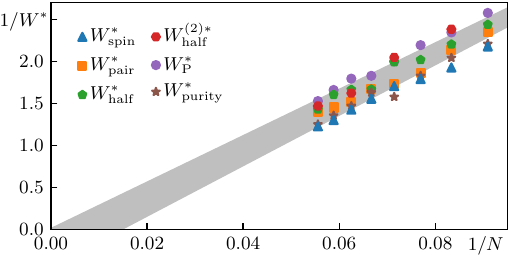}
\vspace{-0.2cm}
\caption{The finite-size scaling of the crossover disorder strength $W^{*}$ for $N\le18$ spins. Triangles, squares, pentagons, hexagons, circles and stars have been calculated from the crossover points $W^*$ of the entanglement entropies of the most weakly coupled spin $\overline{S}_\text{spin}$, of the most strongly coupled pair of spins $\overline{S}_\text{pair}$, of the first type of half bipartition $\overline{S}_\text{half}$, of the second type of half bipartition $\overline{S}_\text{half}^{(2)}$, the participation entropy $\overline{S}_\text{P}$, and the purity $\overline{\gamma}$ of the most weakly coupled spin, respectively. 
The upper and lower boundaries of the shaded area represent linear fits of the function $1/W^* = a/N - b$ for $W_{\mathrm{spin}}^{*}$ and $W_{\mathrm{P}}^{*}$, respectively, using the four largest system sizes. The resulting fitting parameters are $(a_{\mathrm{spin}},b_{\mathrm{spin}}) = (30.03,  0.45)$ and $(a_{\mathrm{P}},b_{\mathrm{P}}) = (27.61, -0.02)$, respectively. 
}
\label{fig:peaks}
\end{figure}

Using exact diagonalization, we established ergodicity-breaking indicators for systems with $N\le 18$. These include measures of non-local quantum correlations, i.e., the entanglement entropies of the most weakly coupled spin, the most strongly coupled pair of spins, and half of spins, as well as the participation entropy, which is sensitive to the structure of energy eigenstates in a given basis. 
Inspired by the studies of the models with well established ergodicity-breaking transitions, such as the three-dimensional Anderson model~\cite{suntajs_prosen_21} and the quantum sun model~\cite{suntajs_24}, we determined the ergodicity-breaking crossover point $W^*$ as the point at which these indicators change most rapidly with disorder $W$. Figure~\ref{fig:peaks} shows $1/W^*$ versus inverse system size $1/N$.
It roughly exhibits a linear scaling, without any signatures of saturation to a non-zero value of $1/W^*$ in the thermodynamic limit.

While the simplest explanation of our results is that there is no ergodicity-breaking phase transition in the thermodynamic limit, there are also a few issues worth emphasizing. First, there is an ambiguity in defining the radius of the available area and, consequently, the disorder strength $W$. Moreover, there is no guarantee that the extrapolating function is linear. These issues are discussed in detail in Appendix~\ref{sec:app_def_W}, where we emphasize that we cannot fully exclude the possibility of an ergodicity-breaking phase transition in the thermodynamic limit. 
It is also worth noting that, at large disorder strengths, the density of states for individual realizations of atom positions becomes highly irregular and varies significantly between realizations, see Appendix~\ref{sec:app_DOS}. This most likely indicates significant finite-size effects. Such behavior emerges at $W \gtrsim 1$ for the system sizes considered, whereas $W^* \lesssim 1$. Therefore, we cannot entirely rule out the possibility that these finite-size effects affect our estimates of $W^*$.

An interesting perspective is to connect our results to the experiment from Ref.~\cite{Franz2022}, which studied a three-dimensional setup with $N_{\rm 3d}\sim 10^3$ particles and focused on the short-time dynamics.
Rescaling the number of particles to our two-dimensional model, we get $N_{\rm 2d} \approx N_{\rm 3d}^{2/3} \approx 100 - 200$.
Based on the upper bound of the shaded gray region in Fig.~\ref{fig:peaks} and setting $1/N = 0.01$, we estimate the crossover point to be at $W^* \approx 3$. This not too large disorder strength suggests that experiments can probe both ergodic ($W<W^*$) and nonergodic ($W>W^*$) regimes.
Moreover, for the specific parameter regime that was experimentally studied in Ref.~\cite{Franz2022}, we estimate the corresponding disorder value to be $W\approx 1.7$, see Appendix~\ref{sec:app_def_W} for details.
Remarkably, the latter experiment observed signatures of pair localization, which is consistent with our results in Sec.~\ref{sec_mscp}.
In particular, that the entanglement entropy of a pair of spins is lower than that of a single spin at large disorder, hence, the non-ergodic state is better approximated by the strongly coupled spin pairs than spins.

\begin{acknowledgments}
We acknowledge discussions with P. Jeglič. This work was supported by the Slovenian Research and Innovation Agency (ARIS), Research core funding Grants No.~P1-0044, N1-0273 and J1-50005, as well as the Consolidator Grant Boundary-101126364 of the European Research Council (ERC).
P.~Ł. acknowledges support from the National Science Centre (NCN), Poland via project 2025/59/D/ST3/00229.
Part of the numerical calculations presented in this paper were performed using supercomputing resources at the Cyberscience Center, Tohoku University.
\end{acknowledgments}

\section*{Data Availability}
Research data associated with this article are available on Zenodo~\cite{ohgane_2026_24948422}.

\appendix

\section{Definition of disorder strength} \label{sec:app_def_W}

\begin{figure}[!b]
\includegraphics[width=1.0\columnwidth]{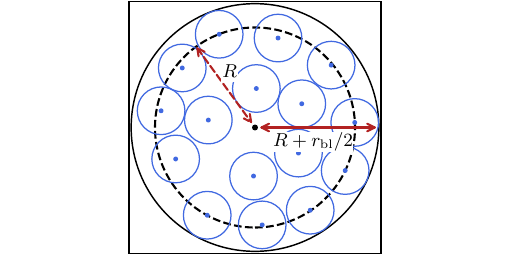}
\vspace{-0.2cm}
\caption{An exemplary configuration of $N=16$ atoms for disorder $W=0.25$. The dashed black circle marks the disc of radius $R$, the solid black circle marks the available area of radius $R + r_{\mathrm{bl}}/2$, while the solid blue circles mark the blocked regions of diameter $r_\text{bl}$.}
\label{fig:disk_radii}
\end{figure}

In the main text, we introduced the disorder strength as
$W = \eta R^{2}/(N r_{\mathrm{bl}}^{2})$, see also Eq.~\eqref{eq_W}.
Recall that $R$ denotes the radius of disk that accommodates the centers of blocked regions with a diameter $r_{\mathrm{bl}}$. This disc is marked with a dashed black circle, while the blocked regions are depicted as solid blue circles in Fig.~\ref{fig:disk_radii}. The definition of $W$ seems reasonable, since the centers of blocked regions correspond to Rydberg atoms, while the disk represents the accessible region for the Rydberg atoms. However, there is a small ambiguity in defining the radius of the available area. 
Here, we consider an alternative definition of a disorder strength,
\begin{eqnarray}
\label{def:Wtilde}
    \tilde{W} = \eta \frac{(R+r_{\mathrm{bl}}/2)^{2}}{Nr_{\mathrm{bl}}^{2}}, \label{eq:tildeW}
\end{eqnarray}
in which the radius of available area is set to $R + r_{\mathrm{bl}}/2$, so that it can accommodate the entire blocked regions, not just their centers. This is illustrated in Fig.~\ref{fig:disk_radii}, where the available area is marked with a solid black circle. The definition of $\tilde{W}$ from Eq.~(\ref{def:Wtilde}) appears equally reasonable as that of $W$.

\begin{figure}[!t]
\includegraphics[width=1.0\columnwidth]{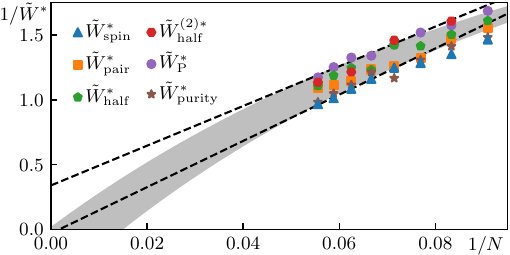}
\vspace{-0.2cm}
\caption{The finite-size scaling of the crossover disorder strength $\tilde{W}^{*}$ for $N\le18$.  Triangles, squares, pentagons, hexagons, circles and stars have been calculated  from the crossover points $\tilde W^*$ of the entanglement entropies of the most weakly coupled spin $\overline{S}_\text{spin}$, of the most strongly coupled pair of spins $\overline{S}_\text{pair}$, of the first type of half bipartition $\overline{S}_\text{half}$, of the second type of half bipartition $\overline{S}_\text{half}^{(2)}$, the participation entropy $\overline{S}_\text{P}$, and the purity $\overline{\gamma}$ of the most weakly coupled spin, respectively.
The upper and lower dashed lines area represent linear fits of the function $1/\tilde W^* = a/N - b$ for $\tilde W_{\mathrm{spin}}^{*}$ and $\tilde W_{\mathrm{P}}^{*}$, respectively, using the four largest system sizes. The resulting fitting parameters are $(\tilde a_{\mathrm{spin}}, \tilde b_{\mathrm{spin}}) = (17.83, 0.03)$ and $(\tilde a_{\mathrm{P}}, \tilde b_{\mathrm{P}}) = (15.31, -0.34)$, respectively. 
The shaded area corresponds to that in Fig.~\ref{fig:peaks}, which becomes curved due to the nonlinear transformation of the parameter $W \to \tilde{W}$.
}
\label{fig:peaks_tildeW}
\end{figure}

Using the same approach as described in the main text for determining $W^*$, we establish the crossover disorder strength $\tilde{W}^*$ from all ergodicity-breaking indicators and illustrate their finite-size scaling in Fig.~\ref{fig:peaks_tildeW}. Subsequently, we perform a linear regression of $1/\tilde{W}^{*}$ when plotted against $1/N$. The ensemble of linear fits, including standard deviations, is enclosed by two dashed lines in Fig.~\ref{fig:peaks_tildeW}. Interestingly, the offsets of linear fits are zero for certain indicators such as $\overline{S}_\text{spin}$, but nonzero for other indicators such as $\overline{S}_\text{P}$.
Observation of the latter is inconsistent with the observation based on Fig.~\ref{fig:peaks}. Alternatively, since one observes a bending downward of some points in Fig.~\ref{fig:peaks_tildeW} as $1/N \to 0$, the linear scaling denoted by the dashed lines in Fig.~\ref{fig:peaks_tildeW} might not hold in the thermodynamic limit. 

Note that the two definitions of a disorder strength are related as follows:
\begin{eqnarray}
\label{eq:relation}
    \tilde{W} = f(W, N) = (\sqrt{W} + \sqrt{\eta/4N})^{2}. \label{eq:relation_W_tildeW}
\end{eqnarray}
Although they become equivalent in the thermodynamic limit $N \rightarrow \infty$, their dependence on the number of spins is generally different. Consequently, if $1/W^{*}$ is linear in $1/N$, then $1/\tilde{W}^{*}$ is not. This can be easily verified by assuming $1/W^{*} = a/N - b$, with $a$ and $b$ being positive constants. By fixing $a$ and $b$ to match the bounds of the shaded area from Fig.~\ref{fig:peaks}, and using the relation from Eq.~(\ref{eq:relation}), we can obtain the corresponding bounds of the shaded area from Fig.~\ref{fig:peaks_tildeW}. The latter appears linear for small $N$ but starts to bend downward for $N \gtrsim 14$.

To summarize, while the scaling analyses such as those in Figs.~\ref{fig:peaks} and~\ref{fig:peaks_tildeW} cannot ultimately determine the fate of the ergodicity-breaking transition in the thermodynamic limit, we note that the only case in which the extrapolations of $1/W^*$ and $1/\tilde{W}^*$ yield the same prediction, is the case in which the linear dashed line and the shaded region in Fig.~\ref{fig:peaks_tildeW} overlap. In the limit $1/N\to 0$, this occurs at $1/W^* \approx 1/\tilde{W}^* \approx 0$.

In contrast to our study, the experiments with Rydberg atoms have been performed in three spatial dimensions~\cite{Signoles2021, Franz2024, Franz2022}. To compare our crossover disorder strengths with those in experiments, we estimate an effective two-dimensional disorder strength from the experimental parameters as follows. We estimate the disorder strength from the ratio of the volume of a sphere with the Wigner–Seitz radius $a_0$ to that of a sphere with the blockade radius $r_{\mathrm{bl}}$, namely $(a_0/r_{\mathrm{bl}})^d$. The Wigner–Seitz radius is the radius of a sphere containing one Rydberg atom on average and is defined as $a_0 = [V/(Nv_d)]^{1/d}$, where $V$ is the volume occupied by the Rydberg atoms and $v_d = \pi^{d/2}/\Gamma(d/2+1)$ is the volume of a $d$-dimensional unit sphere, with $\Gamma(x)$ denoting the Gamma function. The ratio $(a_0/r_{\mathrm{bl}})^d$ is equivalent to the disorder strength defined in Eq.~\eqref{eq_W}, up to a constant factor $\eta$. Indeed, in our model $d=2$, $V = \pi R^2$ and $a_0 = R/\sqrt{N}$, yielding $W = \eta(a_0/r_{\mathrm{bl}})^2$. In Ref.~\cite{Franz2022}, these two radii are given by $a_0 = 7.8~\mu\mathrm{m}$ and $r_{\mathrm{bl}} = 5.6 ~\mu\mathrm{m}$, respectively, and the corresponding disorder strength is estimated to be $W\approx1.70$. We note that the resulting parameter effectively quantifies the disorder strength in a two-dimensional slice of the three-dimensional volume. Similarly, the number of Rydberg atoms in three dimensions, $N\sim 3000$, is reduced to $N^{2/3}\sim 200$ in two dimensions. 
The estimated disorder strength, at which the onset of pair localization is observed experimentally, lies within the ergodic regime of our model. Several possible explanations for this discrepancy can be considered. First, the influence of atoms outside the two-dimensional slice cannot be neglected, and the crossover disorder strength in the experimental system may differ from that obtained in our study. Furthermore, the experiment may probe a prethermal regime in which dynamics are anomalous, and the system may eventually thermalize on longer timescales.

\section{Generating random configurations} \label{sec:app_configurations}
In this section, we explain how we numerically generate random configurations of $N$ atoms that are trapped within a disc of radius $R$ and subjected to the Rydberg blockade with the blockade distance $r_{\mathrm{bl}}$.

One may employ a naive method, in which the positions of atoms are generated successively and randomly. The position of $i$th atom, denoted as $\bm{r}_{i} = (x_{i}, y_{i})$, is accepted if it is not violating the Rydberg blockade imposed by the preceding $i-1$ atoms. Otherwise, a new position is generated for $i$th atom. While this approach may seem appealing, we find that it becomes too slow for a large blockade radius $r_{\mathrm{bl}}\gtrsim R\sqrt{\eta/0.4N}$ due to a high rejection rate.

To avoid this problem, we adopt a different method. It consists of two steps. (i) We prepare an initial configuration, in which atoms are placed on a hexagonal lattice, with possible vacancies. (ii) We perform a large number of iterations, in which we displace atoms from their temporary positions. In this method, the generation of configurations of atoms subjected to the Rydberg blockade comes down to the generation of configurations of rigid circles with radius $r_{\mathrm{bl}}/2$. The details of the protocol are provided below.

In the first step, we prepare an initial configuration of atoms. We assume the hexagonal crystalline configuration that is generated by the primitive translation vectors $(r_{\mathrm{bl}}, 0)$ and $(r_{\mathrm{bl}}/\sqrt{2}, \sqrt{3}r_{\mathrm{bl}}/\sqrt{2})$. It corresponds to the close-packing configuration for $N=19$. Since the number of atoms under investigation is $N \in \left\{10, \dots, 18\right\}$, we randomly select sites in the hexagonal crystal configuration to serve as vacancies.

In the second step, we perform an iterative displacement of atoms. Specifically, we select $i$th atom located at position $\bm{r}_{i}$ and displace it along a random direction $\bm{n}$. The latter is determined by an angle $\phi$ being a random number drawn from a uniform distribution over the interval $[0,2\pi]$. Note that the range of motion of this atom may be restricted by other atoms due to the Rydberg blockade. The maximum possible displacement $l_{\mathrm{Max}}$ is calculated as follows. If the perpendicular distance of an atom, say the $j$th one, from the line defined by the direction vector $\bm{n}$ is smaller than $r_{\mathrm{bl}}$, then it constrains the motion of the $i$th atom. We then calculate the distance $l_{j}$ by which the $i$th atom (i.e., the $i$th rigid circle) has to be displaced from its initial position along the direction $\bm{n}$ in order to come into contact with the $j$th atom (i.e., the $j$th rigid circle). The maximum length $l_{\mathrm{Max}}$ corresponds to the smallest $l_{j}$. If no atoms constrain the motion, $l_{\mathrm{Max}}$ is the distance by which the $i$th atom have to be displaced from its initial position along the direction $\bm{n}$ in order to reach the boundary of the disc.
Once $l_{\mathrm{Max}}$ is determined, we update the position of $i$th atom according to $\bm{r}_{i} \rightarrow \bm{r}_{i} + l_{\mathrm{Max}} s \bm{n}$, where $s$ is a random number drawn from a uniform distribution over the interval $[0,1]$.

After a single iteration, the updated configuration still carries information about the initial configuration. Therefore, we repeat the second step until this information disappears.   
In order to quantify it, we adopt the Kullback-Leibler divergence,
\begin{eqnarray}
D_{\mathrm{KL}}(\rho||\sigma) = \int d\bm{x} \rho(\bm{x}) \log\Biggl[\frac{\rho(\bm{x})}{\sigma(\bm{x})}\Biggr],
\end{eqnarray}
where the integral is calculated numerically over the disc area. The distribution $\rho(\bm{x})$ is selected as a sum of the Lorentz functions pinned to the positions of atoms in the initial configuration $\{ \bm{r}_{i}^{0} \}$ with equal widths $\mu=0.05R$,
\begin{equation}
    \rho(\bm{x}) = \frac{1}{N}\sum_{i} \frac{\mu}{|\bm{x}-\bm{r}^{0}_{i}|^{2}+\mu^{2}}.
\end{equation}
The distribution $\sigma(\bm{x})$ has the same form but the maxima are pinned to the positions of atoms in the updated configuration $\{\bm{r}_{i}^{n_{\mathrm{it}}} \}$. We observe that after $M=500$ iterations, the sample averaged $D_{\mathrm{KL}}(\rho||\sigma)$, where the averaging is performed over independently generated configurations, no longer depends on $M$.

The main idea underlying the method was outlined above.
Nevertheless, for a large blockade radius $r_{\mathrm{bl}}\gtrsim R\sqrt{\eta/0.4N}$, the generated configuration still resembles the initial one after hundreds of iterations. This is a consequence of small distances $l_{\mathrm{Max}}$, by which atoms can be displaced in a single iteration. To obtain truly random configurations, we start simulations with a small blockade radius $r_{\mathrm{bl}^{(i)}}=0.28R$ and perform $100$ iterative displacements of atoms. Then, during the remaining $M-100$ iterations, we increases the blockade radius according to $r_{\mathrm{bl}} \rightarrow r_{\mathrm{bl}}\sqrt[15]{r_{\mathrm{bl}}^{(f)}/r_{\mathrm{bl}}^{(i)}}$, provided that the blockade condition remains satisfied after each update. Here, $r_{\mathrm{bl}}^{(f)}$ denotes the final blockade radius. This updating procedure is performed $15$ times for each atom. As a result, the blockade radius of all atoms eventually reaches the target value $r_{\mathrm{bl}}^{(f)}$. 
This technique can be associated with the simulated annealing technique widely used in optimization problems~\cite{krauth_06}.

\section{Creating bipartitions} \label{sec:app_bipartitions}
Since the Rydberg atoms are not placed on a crystalline lattice, there is no natural definition of a bipartition into subsystem A and environment B with a filling factor $f = N_{\rm A}/N\approx 0.5$. Therefore, in this section, we describe two methods for creating bipartitions that ensure the subsystem A is simply connected.

\subsection{First method}
\label{sec:app_bipartitions1}

The first method is used in the main text and gives rise to results in Fig.~\ref{fig:Sent_half} in Sec.~\ref{sec_half}.
We pick up $\lfloor N/2 \rfloor$ atoms that are closest to a certain reference point $\bm{X}$, with the choice of $\bm{X}$ detailed below. In this way, atoms from the subsystem A form a compact cloud. However, the subsystem would always be circular and hence elongated patterns, including crescent splits, would be neglected.
To resolve this, we perform the transformation from circles to ellipses when calculating the distance from $\bm{X}$.

The transformation needs two parameters, $\theta$ and $\phi$. 
The first one controls in which direction the space is stretched, while the other one controls to what extent the space is stretched. 
We begin with the rotation of the coordinate system around the origin by $\theta$, which is implemented by 
\begin{equation}
    \mathcal{R}_{\theta} = \begin{pmatrix}
    \mathrm{cos}\theta & -\mathrm{sin}\theta \\
    \mathrm{sin}\theta & \mathrm{cos}\theta \\
    \end{pmatrix}.
\end{equation}
Next, we stretch one axis and compress the other one with the scaling factors determined by $\phi$. This is implemented by 
\begin{equation}
    \mathcal{L}_{\phi} = \begin{pmatrix}
\mathrm{tan}\phi & 0 \\
0 & \mathrm{cot}\phi \\
\end{pmatrix}.
\end{equation}
In other words, the coordinates are transformed according to $(x,y)\rightarrow (x',y') = \mathcal{L}_{\phi}\mathcal{R}_{\theta}(x,y)$. The distance between the $i$th atom located at position $\bm{r}_{i}$ and the reference point $\bm{X}$ is calculated as 
\begin{equation}
    d_{\theta,\phi}(\bm{r}_{i}, \bm{X}) = \sqrt{(x_{i}'-X')^{2} + (y_{i}'-Y')^{2}}.
\end{equation}
Thus, the subsystem A is obtained by picking up $\lfloor N/2 \rfloor$ atoms with the smallest $d_{\theta,\phi}(\bm{x}_{i},\bm{X})$.

Note that a single set of parameters $\{\bm{X}, \theta, \phi\}$ corresponds to a single bipartition. 
To obtain an ensemble of bipartitions, we parameterize $\bm{X}=(\beta\mathrm{cos}\alpha, \beta \mathrm{sin}\alpha)$ with $\alpha \equiv (\sqrt{5}n -\lfloor \sqrt{5}n\rfloor)\pi$ and $\beta \equiv (\sqrt{7}n -\lfloor \sqrt{7}n\rfloor)R$. Simultaneously, $\theta = (\sqrt{2}n -\lfloor \sqrt{2}n\rfloor)\pi$ and $\phi =(\sqrt{3} n -\lfloor \sqrt{3}n\rfloor)\pi$. The parameter $n\in \mathbb{N}$ is iteratively increased until $100$ inequivalent bipartitions are generated.

\subsection{Second method}
\label{sec:app_bipartitions2}

\begin{figure}[!t]
\includegraphics[width=1.0\columnwidth]{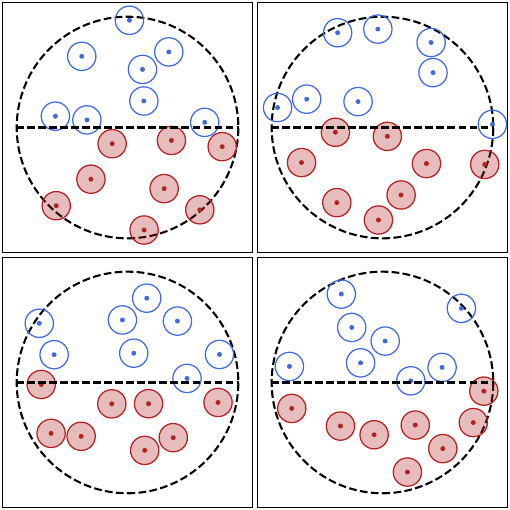}
\vspace{-0.2cm}
\caption{Bipartitions of exemplary configurations of $N=16$ atoms for disorder $W=0.869$. The subsystem A is bounded by the horizontal dashed line, as explained in the text in Appendix~\ref{sec:app_bipartitions2}.}
\label{fig:Bipartition_1}
\end{figure}

\begin{figure}[!b]
\includegraphics[width=1.0\columnwidth]{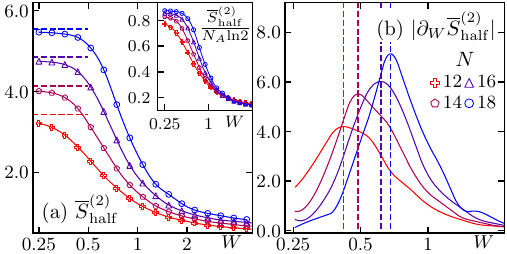}
\vspace{-0.2cm}
\caption{(a) Entanglement entropy $\overline{S}_\text{half}^{(2)}$ of half of spins and (b) its derivative $|\partial_W \overline{S}_\text{half}^{(2)}|$ versus $W$. The bipartitions were obtained using the second method described in Appendix~\ref{sec:app_bipartitions2}. 
All results were averaged over $400$ ($231$ for $N=11$) energy eigenstates and $10^{3}-10^{4}$ Hamiltonian realizations. Each dashed horizontal line in (a) corresponds to the entanglement entropy averaged over Haar-random pure states in the Hilbert space with a fixed number of down spins, $S_\text{pure}$, which is defined in Eq.~(45) from Ref.~\cite{PRXQuantum.3.030201}. 
Specifically, $S_{\mathrm{pure}} \approx 3.43, 4.14, 4.85$ and $5.55$ for $L=12$--$18$, respectively.
The inset in (a) shows $\overline{S}_\text{half}^{(2)}/(N_{\rm A}\ln 2)$ for a single symmetry sector with $S^z_\text{tot}=1/2$. Maxima of $|\partial_W \overline{S}_\text{half}^{(2)}|$ emerge at $W_{\rm half}^{(2)*}$ and are marked with dashed vertical lines in (b).
The scaling of $W_{\rm half}^{(2)*}$ with $N$ is shown in Fig.~\ref{fig:peaks}.
}
\label{fig:Sbipart}
\end{figure}

We now consider an alternative method of performing a bipartition. It begins by drawing a line that divides the disk into two semi-circles with equal areas, see the dashed horizontal line in Fig~\ref{fig:Bipartition_1}. We initialize the atomic positions, $\mathbf{r}_i$, so that they are equally distributed between the two semi-circles. Then, we iteratively update their positions, $\mathbf{r}_{i} \rightarrow l_{\mathrm{Max}} s \bm{n}$, while ensuring that they do not cross into the opposite semi-circle. We show bipartitions for exemplary configurations of $N=16$ atoms for disorder $W=0.869$ in Fig.~\ref{fig:Bipartition_1}.

\begin{figure}[!b]
\includegraphics[width=1.0\columnwidth]{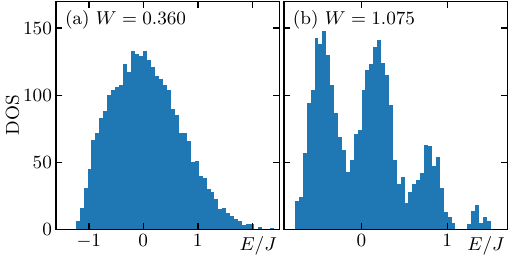}
\vspace{-0.5cm}
\caption{
Density of states (DOS) for a single configuration of $N=14$ spins. We consider disorders (a)~$W=0.360$ and (b)~$W=1.075$ that are below and above the ergodicity-breaking crossover, respectively. The histogram is constructed using $50$ bins.
}
\label{fig:DOS}
\end{figure}

Although the two methods for constructing bipartitions are markedly different, they yield similar entanglement entropies, both qualitatively and quantitatively. The entanglement entropy calculated using the first bipartitioning method, $\overline{S}_\text{half}$, is discussed in the main text and shown in Fig.~\ref{fig:Sent_half}, while the entanglement entropy calculated using the second bipartitioning method, $\overline{S}_\text{half}^{(2)}$, is depicted in Fig.~\ref{fig:Sbipart}.
The resulting values of the crossover points $W_{\rm half}^{(2)*}$ are shown in Fig.~\ref{fig:peaks} in the main text.

\section{Density of states} \label{sec:app_DOS}

In this section, we argue that the ergodicity-breaking crossover also coincides with considerable changes in the density of states (DOS), as illustrated in Fig.~\ref{fig:DOS}. Below the ergodicity-breaking crossover, the DOS for a single configuration of spins is smooth, as depicted in Fig.~\ref{fig:DOS}(a) for $N=14$ and $W=0.360$, and shows minimal variation across different configurations (not shown). In contrast, above the ergodicity-breaking crossover, the DOS for a single spin configuration develops pronounced peaks, as shown in Fig.~\ref{fig:DOS}(b) for $N=14$ and $W=1.075$, with the specific pattern varying significantly between configurations (not shown).

\FloatBarrier
\bibliographystyle{biblev1}
\bibliography{references}

\end{document}